\newif\iflong\longfalse

\documentclass[a4paper,USenglish,cleveref,autoref,thm-restate,numberwithinsect]{lipics-v2021}

\hideLIPIcs
\nolinenumbers

\usepackage{tabularx}
\usepackage{tikz}
\usetikzlibrary{arrows.meta,fit,backgrounds}

\title{Characterizing Label-Connected Directed Graphs}

\author{Nils Morawietz}{Institute of Computer Science, Friedrich Schiller University Jena, Germany}{nils.morawietz@uni-jena.de}{https://orcid.org/0000-0002-7283-4982}{}

\authorrunning{N. Morawietz}

\Copyright{Nils Morawietz}



\acknowledgements{We want to thank Thomas Erlebach, Ralf Klasing, and Ana Silva for initial discussions about gossiping in directed graphs.}

\newcommand{\N}{\mathbb{N}}
\newcommand{\Oh}{\mathcal{O}}
\newcommand{\DG}{\textnormal{\textsc{Directed Gossiping}}}
\newcommand{\inarcs}[1]{\delta^{-}_{D}(#1)}
\newcommand{\dep}{\operatorname{dep}}
\newcommand{\Bin}{B^{-}}
\newcommand{\Bout}{B^{+}}
\newcommand{\Ain}{A^{-}}
\newcommand{\Aout}{A^{+}}
\newcommand{\ts}{t^{*}}
\newcommand{\informed}{\mathsf{informed}}
\newcommand{\sealed}{\mathsf{sealed}}
\newcommand{\splittime}{\mathsf{split}}

\newcommand{\problemdef}[3]{
  \begin{center}
  \begin{minipage}{0.97\linewidth}
    \noindent\textsc{#1}\par\smallskip
    \noindent\begin{tabularx}{\linewidth}{@{}l@{\ \ }X@{}}
      \textbf{Input:} & #2\\
      \textbf{Question:} & #3
    \end{tabularx}
  \end{minipage}
  \end{center}}

\begin{document}

\maketitle

\begin{abstract}
In the one-way variant of the classical gossip problem, each of $n$~participants initially knows a distinct secret, and in each call one participant sends all secrets they currently know to one other participant.
We study which communication networks allow all participants to learn all secrets if each connection may be used for at most one call:
A digraph is \emph{label-connected} if each of its arcs can be assigned a time label such that for each ordered pair~$(u,v)$ of vertices, there is a path from~$u$ to~$v$ along which the labels are strictly increasing.
Our main result is that a digraph is label-connected if and only if it contains an in-branching and an out-branching that are arc-disjoint and rooted at the same vertex.
Hence, whenever complete gossiping is possible, it is also possible by first gathering all secrets at one vertex and broadcasting them afterwards.
This is in contrast to the undirected setting, where a second type of witness is unavoidable.
Our characterization answers a question of Burosch and Laborde from 1992.
The root of the two branchings can, in general, not be chosen as the first vertex that learns all secrets.
Instead, we identify a suitable root via a nested sequence of vertex sets that successively stop receiving information from the outside.
As consequences, we obtain that a temporally connecting labeling can be transformed into such a pair of branchings in polynomial time, that every arc-minimal label-connected digraph has exactly $2n-2$ arcs, and that recognizing label-connected digraphs is NP-complete even on oriented graphs with exactly $2n-2$ arcs in which each vertex has in-degree and out-degree at most two.
The corresponding instances of the undirected problem can be solved in polynomial time.
Moreover, the problem becomes polynomial-time solvable if the directions of the calls can be chosen: the edges of an undirected multigraph can be oriented such that the resulting digraph is label-connected if and only if the multigraph contains two edge-disjoint spanning trees.
\end{abstract}

\section{Introduction}\label{sec:intro}

In the classical \emph{gossip problem}, each of $n$~participants initially knows a distinct secret.
The participants communicate via telephone calls and, whenever two participants call each other, they exchange all secrets they currently know.
The question of the minimum number of calls after which every participant knows every secret was answered independently by several groups of authors in the early 1970s: $2n-4$ calls are necessary and sufficient for each~$n\geq 4$~\cite{Tij71,BS72,HMS72,Bum81}.
Since then, numerous variants of the problem have been studied; we refer to the survey of Hedetniemi et al.~\cite{HHL88} for an overview.
One of the earliest variants replaces telephone calls by one-way communication such as letters or telegrams: in each call, one participant sends all secrets they currently know to one other participant, but learns nothing in return.
Harary and Schwenk~\cite{HS74} showed that in this variant $2n-2$ calls are necessary and sufficient (see also~\cite{Gol74}).
Recently, Bellitto et al.~\cite{BBCEM26} generalized this result to the setting where the secret of each participant only has to reach a prescribed set of other participants.

Instead of minimizing the number of calls, one may ask which communication networks allow for complete gossiping at all if each connection of the network may be used for at most one call.
For telephone calls, this question was introduced by Göbel, Cerdeira, and Veldman~\cite{GCV91}:
They call an undirected graph \emph{label-connected} if its edges can be labeled with numbers such that for each ordered pair~$(u,v)$ of vertices, there is a path from~$u$ to~$v$ along which the labels are increasing.
Here, the label of an edge is the point in time at which the corresponding call takes place.
In the terminology of temporal graphs~\cite{KKK02,CCS24}, a graph is thus label-connected if it admits a labeling with one time label per edge such that the resulting temporal graph is temporally connected with respect to strict temporal paths.
Göbel et al.~\cite{GCV91} showed that recognizing label-connected graphs is NP-complete.
From a structural point of view, label-connected graphs are nevertheless well understood:
By a classical characterization~\cite{BLM88,BL92,Kru96}, a graph with at least two vertices is label-connected if and only if it contains two spanning trees that share at most one edge, or a second type of witness that is built around a cycle of length at least four.
This characterization was recently the starting point for a systematic study of the parameterized complexity of recognizing label-connected graphs~\cite{KMMMS26} and for a characterization of the degree sequences that can be realized by label-connected graphs~\cite{CDM25}.

In this work, we consider the same question for one-way communication.
Here, the communication network is a digraph~$D=(V,A)$ and a \emph{labeling} $\lambda\colon A\to\N$ assigns to each arc the point in time at which the corresponding call takes place.
A path of~$D$ is \emph{temporal} if the labels of its arcs are strictly increasing, and~$\lambda$ is \emph{temporally connecting} if for each ordered pair~$(u,v)$ of vertices, there is a temporal path from~$u$ to~$v$.
In other words, $\lambda$ is temporally connecting if and only if after all calls every participant knows every secret.
In analogy to the undirected setting, we call a digraph \emph{label-connected} if it admits a temporally connecting labeling.
This leads to the following problem.

\problemdef{\DG}
{A digraph~$D$.}
{Is $D$ label-connected?}

A natural way to obtain a temporally connecting labeling is to first gather all secrets at one vertex~$r$ and to broadcast them from~$r$ afterwards.
Since each arc can be used only once, this requires an in-branching and an out-branching of~$D$ that are both rooted at~$r$ and that are arc-disjoint.
In the literature on digraphs, such a pair of branchings is called a \emph{good pair} rooted at~$r$~\cite{GS20}, and in the literature on temporal graphs, the vertex~$r$ is called a \emph{pivot}~\cite{KMMMS26,CDM25}.
That a good pair yields a temporally connecting labeling is folklore and was used, for example, to temporalize digraphs~\cite{BTV24}.
In the undirected setting, the analogous structure consists of two edge-disjoint spanning trees.
This structure is sufficient for label-connectedness, but it is not necessary: the cycle on four vertices is label-connected, as witnessed by the optimal solution of the gossip problem for four participants.

\subsection{Our Contribution}

Our main result is that in the directed setting, a good pair is not only sufficient but also necessary for label-connectedness.

\begin{theorem}\label{thm:main}
A digraph~$D$ is label-connected if and only if there is a vertex~$r$ of~$D$ such that~$D$ contains an in-branching and an out-branching that are arc-disjoint and both rooted at~$r$.
\end{theorem}

In other words, whenever the arcs of a digraph can be scheduled such that every participant learns every secret, they can also be scheduled such that one participant first learns all secrets and all secrets are distributed from this participant afterwards.
Hence, in contrast to the undirected setting, a single type of witness suffices.
We note that \Cref{thm:main} also holds for digraphs with parallel arcs, which model connections that may be used for several calls.

\Cref{thm:main} answers a question from the gossip literature:
In their overview on label-connected graphs, Burosch and Laborde~\cite{BL92} asked for a characterization of the label-connected directed graphs.
Moreover, \Cref{thm:main} shows that the strategy of first gathering and then broadcasting all secrets, which also underlies recent results on temporalizations of digraphs~\cite{BBCOV23,BTV24}, is without alternative if all ordered pairs of vertices have to be connected; we discuss this below.

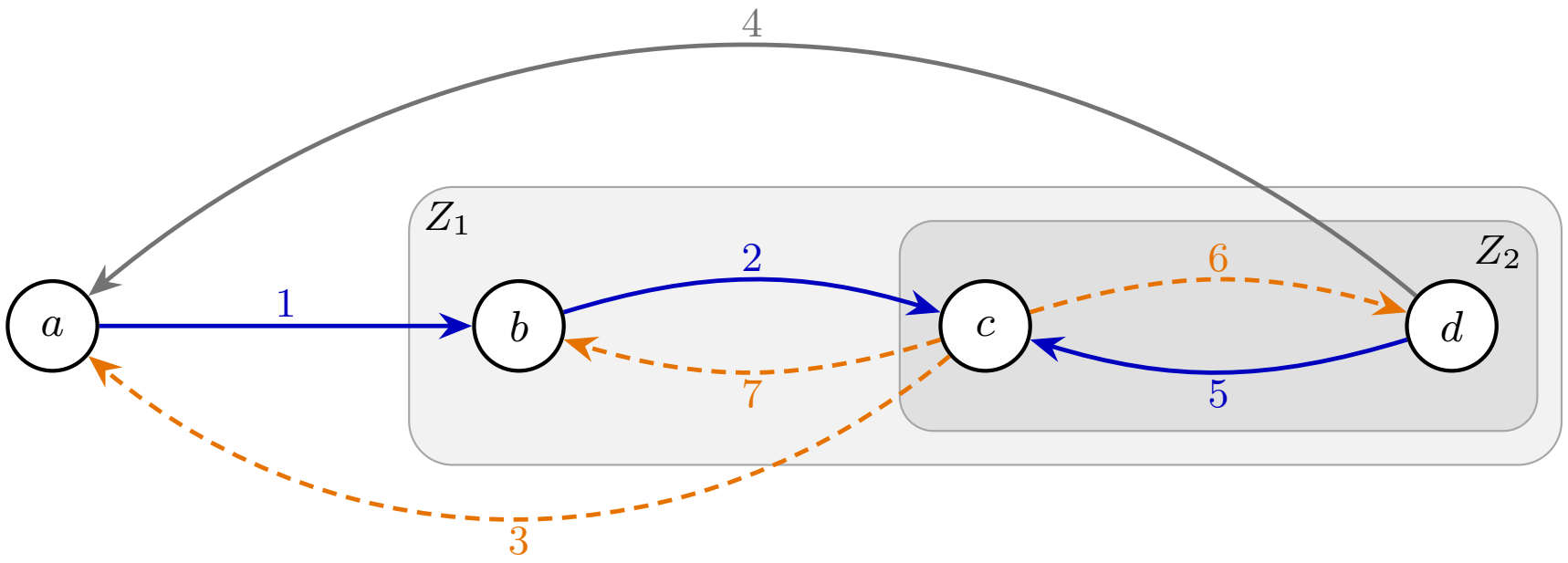
\begin{figure}[t]
\centering
\begin{tikzpicture}[
  vertex/.style={circle,draw,thick,inner sep=0pt,minimum size=6.5mm,fill=white,font=\small},
  arc/.style={-{Stealth[length=2.4mm,width=1.9mm]},line width=0.9pt},
  inarc/.style={arc,blue!75!black},
  outarc/.style={arc,orange!90!black,densely dashed},
  otherarc/.style={arc,black!55},
  lab/.style={font=\footnotesize,inner sep=1.5pt},
  x=1.3cm,y=1.3cm]
  \node[vertex] (a) at (0,0) {$a$};
  \node[vertex] (b) at (2.6,0) {$b$};
  \node[vertex] (c) at (5.2,0) {$c$};
  \node[vertex] (d) at (7.8,0) {$d$};
  \begin{scope}[on background layer]
    \node[fit=(b)(c)(d),rounded corners=9pt,fill=black!5,draw=black!35,inner xsep=13pt,inner ysep=19pt] (Z1) {};
    \node[fit=(c)(d),rounded corners=7pt,fill=black!12,draw=black!35,inner xsep=8pt,inner ysep=12pt] (Z2) {};
  \end{scope}
  \node[font=\footnotesize,anchor=north west,inner sep=3pt] at (Z1.north west) {$Z_1$};
  \node[font=\footnotesize,anchor=north east,inner sep=3pt] at (Z2.north east) {$Z_2$};
  \draw[inarc]    (a) to node[lab,above] {$1$} (b);
  \draw[inarc]    (b) to[bend left=17] node[lab,above] {$2$} (c);
  \draw[outarc]   (c) to[bend left=17] node[lab,below] {$7$} (b);
  \draw[outarc]   (c) to[bend left=17] node[lab,above] {$6$} (d);
  \draw[inarc]    (d) to[bend left=17] node[lab,below] {$5$} (c);
  \draw[outarc]   (c) to[bend left=40] node[lab,below] {$3$} (a);
  \draw[otherarc] (d) to[bend right=40] node[lab,above] {$4$} (a);
\end{tikzpicture}
\caption{A temporally connecting labeling~$\lambda$ of a digraph~$D$; the label of each arc is shown next to the arc.
The vertex~$a$ is the first vertex that is reached by all other vertices, but~$D$ contains no good pair rooted at~$a$, since~$(b,c)$ is the only arc with tail~$b$ and the only arc that enters~$\{c,d\}$.
Our construction considers the nested sets~$V\supsetneq Z_1\supsetneq Z_2$ and chooses the root~$c$.
The arcs of the resulting in-branching are solid blue and the arcs of the resulting out-branching are dashed orange.}
\label{fig:example}
\end{figure}

\subparagraph*{Proof Idea.}
The backward direction of \Cref{thm:main} is the folklore observation discussed above.
For the forward direction, consider a temporally connecting labeling~$\lambda$ of~$D$.
The main difficulty is to find a suitable root.
The natural candidate is the first vertex~$v$ that is reached by all other vertices, that is, the first participant that learns all secrets:
The arcs that are used until this point in time contain an in-branching rooted at~$v$, and one might hope that the remaining arcs contain an out-branching rooted at~$v$.
This hope is, however, not justified.
We present a temporally connected temporal digraph in which~$v$ is not the root of any good pair (see \Cref{fig:example}).
The reason is that some part of the network may stop receiving information from the remaining vertices long before~$v$ learns all secrets.
To cope with this, we consider vertex sets that are \emph{sealed} at some point in time, that is, vertex sets that are not entered by any arc with a larger label.
We define a nested sequence $V=Z_0\supsetneq Z_1\supsetneq\dots\supsetneq Z_k$ of vertex sets, where~$Z_j$ is the first part of~$Z_{j-1}$ that is sealed, provided that this happens before any vertex of~$Z_{j-1}$ has learned all secrets.
The root~$r$ is then the first vertex of the last set~$Z_k$ that learns all secrets.
For this root, we choose the in-branching in which each vertex uses its latest possible departure towards~$r$, and we show by induction over the sequence that the remaining arcs contain an out-branching rooted at~$r$.

\subparagraph*{Consequences.}
The proof of \Cref{thm:main} is constructive: given a temporally connecting labeling, a good pair can be computed in polynomial time (\Cref{prop:algo}).
Since the union of a good pair has exactly $2n-2$ arcs, \Cref{thm:main} moreover implies that every arc-minimal label-connected digraph has exactly $2n-2$ arcs (\Cref{cor:arcs}), which complements the lower bound of Harary and Schwenk~\cite{HS74}.

By \Cref{thm:main}, \DG{} is the problem of deciding whether a digraph contains a good pair whose root is not prescribed.
For a prescribed root, this problem is known to be NP-complete due to a result of Thomassen (see~\cite{BJ91}).
We show that \DG{} is NP-complete even on the sparsest possible instances.
Here, an \emph{oriented graph} is a digraph without parallel arcs and without cycles of length two.

\begin{theorem}\label{thm:hardness}
\DG{} is NP-complete, even if restricted to oriented graphs with exactly $2n-2$ arcs in which each vertex has in-degree at most two and out-degree at most two.
\end{theorem}

This reveals a sharp contrast to the undirected setting:
Label-connected graphs with the minimum number of $2n-4$ edges can be recognized in polynomial time~\cite{GCV91}; more generally, recognizing label-connected graphs is fixed-parameter tractable with respect to the excess $m-(2n-4)$ via a randomized algorithm, and it is polynomial-time solvable on multigraphs of maximum degree four~\cite{KMMMS26}.
Note that in the instances of \Cref{thm:hardness} the excess is zero and each vertex is incident with at most four arcs.
Hence, although the directed setting admits the simpler characterization, the recognition problem is harder on these restricted instances.

The situation changes if the directions of the calls are not prescribed.
In the gossip literature, one-way calls were also studied in undirected networks, where each connection can be used in either direction~\cite{KCV92,HKPRU05}.
If each connection may be used for at most one call, then \Cref{thm:main} settles which networks allow for complete gossiping in this setting:
The edges of an undirected multigraph~$G$ can be oriented such that the resulting digraph is label-connected if and only if~$G$ contains two edge-disjoint spanning trees (\Cref{cor:orientation}).
Consequently, one can decide in polynomial time whether such an orientation exists (\Cref{cor:orientation-algo}).
In other words, it is NP-complete to decide whether a \emph{given} orientation of an undirected graph is label-connected, whereas one can decide in polynomial time whether \emph{some} orientation of the graph is label-connected.

Finally, \Cref{thm:main} has consequences for temporalizations of digraphs.
Mertzios et al.~\cite{MMS19} showed that each strongly connected digraph can be made temporally connected by assigning at most two labels to each arc; \Cref{thm:main} characterizes the digraphs for which one label per arc suffices.
Moreover, Balliu et al.~\cite{BBCOV23} introduced the problem of assigning one label to each arc such that the number of ordered pairs of vertices that are connected by temporal paths is maximized; in these terms, \Cref{thm:hardness} states that it is NP-hard to decide whether \emph{all} pairs can be connected.
Balliu et al.~\cite{BBCOV23} conjectured, and Bessy et al.~\cite{BTV24} proved, that each strongly connected digraph contains an in-branching and an out-branching of two subdigraphs that are arc-disjoint, have the same root, and each contain a constant fraction of the vertices; gathering the secrets along the former and broadcasting them along the latter connects a constant fraction of all ordered pairs of vertices.
\Cref{thm:main} shows that \emph{all} ordered pairs can be connected if and only if these two branchings can be chosen to be spanning.

\subsection{Related Work}

\subparagraph*{Gossiping.}
Harary and Schwenk~\cite{HS74} also studied the setting where only calls along the edges of a given connected graph or along the arcs of a given strongly connected digraph are allowed, but where each edge or arc may be used for arbitrarily many calls.
In the directed case, $2n-2$ calls are then still necessary and sufficient.
Bellitto et al.~\cite{BBCEM26} determined the minimum number of one-way calls that are needed if, for a given \emph{request digraph}~$R$ on the set of participants, the secret of~$u$ only has to reach~$v$ for each arc~$(u,v)$ of~$R$:
this number equals $n-c+f$, where~$c$ denotes the number of weakly connected components of~$R$ and~$f$ denotes the size of a smallest feedback vertex set of~$R$.
For the complete request digraph, this yields the bound~$2n-2$ of Harary and Schwenk.
In their setting, each pair of participants may communicate arbitrarily often.
The structure of gossip schemes with two-way calls in which each edge is used at most once is described by the characterization of label-connected graphs mentioned above~\cite{BLM88,BL92,GCV91}.
Krumme~\cite{Kru96} proved a reordering theorem for complete gossip schemes from which this characterization follows, and Klasing et al.~\cite{KMMMS26} recently gave a self-contained proof.
Carnevale et al.~\cite{CCSch26} revisited several structural results of the gossip literature in the terminology of temporal graphs.
All these structural results concern two-way calls.
To the best of our knowledge, the networks that allow for complete gossiping with one-way calls if each arc is used at most once have not been characterized before.
Such a characterization was asked for by Burosch and Laborde~\cite{BL92}.

\subparagraph*{Temporal graphs.}
A temporal graph is a graph whose edges are only available at certain points in time~\cite{KKK02,CCS24}.
Problems that ask to assign time labels to the edges of a given static graph such that the resulting temporal graph has some desired connectivity properties were studied, for example, by Mertzios et al.~\cite{MMS19} and Akrida et al.~\cite{AGMS17}; see also~\cite{EMM25,CDM25,KMMMS26} for related realization problems.
In particular, Erlebach et al.~\cite{EMM25} studied the complexity of deciding whether a given digraph is the \emph{reachability graph} of some temporal graph or temporal digraph, that is, whether its arcs are exactly the ordered pairs of vertices that are connected by temporal paths.
In these terms, a digraph~$D$ is label-connected if and only if the complete digraph is the reachability graph of some temporal digraph that is obtained by assigning one label to each arc of~$D$.
Without the restriction to a prescribed underlying digraph, the directed variant of this realization problem with one label per arc and strict temporal paths is trivial (see~\cite{EMM25}); \Cref{thm:hardness} shows that with this restriction, the problem is NP-hard even if all ordered pairs have to be connected.
Balliu et al.~\cite{BBCOV23} introduced the problem of assigning one label to each arc of a digraph such that the number of ordered pairs of vertices that are connected by a temporal path is maximized, and showed that this problem is NP-hard even on strongly connected digraphs.
They conjectured that each strongly connected digraph contains an in-tree and an out-tree, that is, an in-branching and an out-branching of two subdigraphs, that are arc-disjoint, have the same root, and each contain a constant fraction of the vertices.
This conjecture was proven by Bessy et al.~\cite{BTV24}, who showed that the two trees can be chosen such that each of them has size at least~$n/6$.

\subparagraph*{Arc-disjoint branchings.}
By a classical result of Edmonds, one can decide in polynomial time whether a digraph contains two arc-disjoint out-branchings; see the monograph of Bang-Jensen and Gutin~\cite{BJG09}.
In contrast, Thomassen showed that it is NP-complete to decide whether a digraph contains an out-branching and an in-branching that are arc-disjoint and rooted at the same given vertex (see~\cite{BJ91}), and Bang-Jensen and Simonsen~\cite{BS13} showed that finding an arc-disjoint out-branching and in-branching remains NP-complete on $2$-regular digraphs.
P\'eroche~\cite{Per84} showed that it is NP-complete to decide whether the arc set of a $2$-regular digraph can be decomposed into two Hamiltonian cycles; see also Bang-Jensen and Yeo~\cite{BJY12}.
The existence of arc-disjoint in- and out-branchings was studied for several classes of digraphs; see, for example,~\cite{BJ91,GS20,BBHY22} and the references therein.
Thomassen~\cite{Tho89} conjectured that each digraph of sufficiently large arc-connectivity contains a good pair (see~\cite{BBHY22}).
By \Cref{thm:main}, this conjecture would imply that each digraph of sufficiently large arc-connectivity is label-connected.

\subparagraph*{Organization.}
After introducing the necessary notation in \Cref{sec:prelims}, we prove \Cref{thm:main} in \Cref{sec:characterization}.
In \Cref{sec:consequences}, we discuss its consequences, including the result on orientations of undirected multigraphs, and prove \Cref{thm:hardness}.
We conclude with open questions in \Cref{sec:conclusion}.

\section{Preliminaries}\label{sec:prelims}

For integers~$i$ and~$j$, we define $[i,j]:=\{k\in\mathbb{Z}: i\leq k\leq j\}$.
By~$\N$ we denote the set of positive integers.

\subparagraph*{Digraphs.}
A \emph{directed multigraph} (\emph{digraph} for short) $D=(V,A)$ consists of a finite set~$V$ of \emph{vertices} and a finite set~$A$ of \emph{arcs}, where each arc has a \emph{tail} and a \emph{head}, which are two distinct vertices.
An arc with tail~$u$ and head~$v$ is a \emph{$(u,v)$-arc}, and we write~$a=(u,v)$ to indicate that~$a$ is a $(u,v)$-arc.
We explicitly allow \emph{parallel arcs}, that is, distinct arcs with the same tail and the same head.
Throughout this work, $n$ denotes the number of vertices and $m$ denotes the number of arcs of the digraph under consideration.
The \emph{in-degree} (\emph{out-degree}) of a vertex~$v$ is the number of arcs with head (tail)~$v$.
For a vertex set~$Y\subseteq V$, an arc \emph{enters}~$Y$ if its head is contained in~$Y$ and its tail is not, and we denote by~$\inarcs{Y}$ the set of arcs of~$D$ that enter~$Y$.
For an arc set~$F\subseteq A$, we let $D-F:=(V,A\setminus F)$, and for a vertex~$v$, we denote by~$D-v$ the digraph obtained from~$D$ by removing~$v$ and all arcs with head or tail~$v$.

A \emph{walk} from~$v_0$ to~$v_\ell$ in~$D$ is a sequence $(a_1,\dots,a_\ell)$ of arcs such that~$a_i$ is a $(v_{i-1},v_i)$-arc for each~$i\in[1,\ell]$.
Such a walk is a \emph{$(v_0,v_\ell)$-path} if the vertices $v_0,\dots,v_\ell$ are pairwise distinct, and it is a \emph{cycle} if~$\ell\geq 2$, $v_0=v_\ell$, and the vertices $v_1,\dots,v_\ell$ are pairwise distinct.
A path or cycle is \emph{Hamiltonian} if it visits each vertex of~$D$.
A digraph is \emph{strongly connected} if it contains a $(u,v)$-path for each ordered pair~$(u,v)$ of vertices.
An \emph{oriented graph} is a digraph without parallel arcs and without cycles of length two.

\subparagraph*{Branchings.}
Let~$r$ be a vertex of~$D$.
An \emph{out-branching} of~$D$ rooted at~$r$ is a digraph $\Bout=(V,\Aout)$ with~$\Aout\subseteq A$ such that~$r$ has in-degree zero in~$\Bout$, each other vertex has in-degree exactly one in~$\Bout$, and~$\Bout$ contains an $(r,v)$-path for each~$v\in V$.
Symmetrically, an \emph{in-branching} of~$D$ rooted at~$r$ is a digraph $\Bin=(V,\Ain)$ with~$\Ain\subseteq A$ such that~$r$ has out-degree zero in~$\Bin$, each other vertex has out-degree exactly one in~$\Bin$, and~$\Bin$ contains a $(v,r)$-path for each~$v\in V$.
Note that each branching has exactly $n-1$ arcs and that the mentioned paths are unique.
A \emph{good pair} of~$D$ rooted at~$r$ is a pair~$(\Bin,\Bout)$ that consists of an in-branching~$\Bin$ and an out-branching~$\Bout$ of~$D$ that are both rooted at~$r$ and that are \emph{arc-disjoint}, that is, that have no arc in common~\cite{GS20}.
We will use the following well-known fact:
A digraph~$D$ contains an out-branching rooted at~$r$ if and only if~$D$ contains an $(r,v)$-path for each vertex~$v$, which is the case if and only if $\inarcs{Y}\neq\emptyset$ for each nonempty vertex set~$Y\subseteq V\setminus\{r\}$.

\subparagraph*{Temporal digraphs.}
A \emph{labeling} of a digraph~$D=(V,A)$ is a function~$\lambda\colon A\to\N$, and the pair~$(D,\lambda)$ is a \emph{temporal digraph}.
Note that each arc receives exactly one label.
A walk~$(a_1,\dots,a_\ell)$ is \emph{temporal} if $\lambda(a_1)<\lambda(a_2)<\dots<\lambda(a_\ell)$, that is, we only consider strict temporal walks.
Since removing a closed subwalk from a temporal walk results in a temporal walk, there is a temporal walk from~$u$ to~$v$ if and only if there is a temporal $(u,v)$-path.
A temporal digraph~$(D,\lambda)$ is \emph{temporally connected} if it contains a temporal $(u,v)$-path for each ordered pair~$(u,v)$ of vertices.
In this case, $\lambda$ is a \emph{temporally connecting} labeling of~$D$.
A digraph is \emph{label-connected} if it admits a temporally connecting labeling.
Clearly, each label-connected digraph is strongly connected.

We may assume that no two arcs receive the same label.

\begin{observation}\label{obs:bijective}
Each label-connected digraph~$D=(V,A)$ admits a temporally connecting labeling $\lambda\colon A\to[m]$ that is a bijection.
\end{observation}
\begin{proof}
Let~$\lambda'$ be a temporally connecting labeling of~$D$.
Order the arcs of~$D$ by non-decreasing labels with respect to~$\lambda'$, where ties are broken arbitrarily, and let~$\lambda(a)$ be the position of the arc~$a$ in this order.
Since $\lambda'(a)<\lambda'(a')$ implies $\lambda(a)<\lambda(a')$ for all arcs~$a$ and~$a'$, each temporal path of~$(D,\lambda')$ is a temporal path of~$(D,\lambda)$.
\end{proof}

\section{The Characterization}\label{sec:characterization}

In this section, we prove \Cref{thm:main}.
We start with the folklore direction.

\subsection{From Good Pairs to Labelings}

\begin{lemma}\label{lem:easy}
Let~$D$ be a digraph that contains a good pair rooted at some vertex~$r$.
Then, $D$ is label-connected.
Moreover, given the good pair, a temporally connecting labeling of~$D$ can be computed in $\Oh(n+m)$~time.
\end{lemma}
\begin{proof}
Let~$(\Bin,\Bout)$ be a good pair of~$D$ rooted at~$r$.
For each vertex~$v$, let~$d^-(v)$ denote the number of arcs of the $(v,r)$-path in~$\Bin$ and let~$d^+(v)$ denote the number of arcs of the $(r,v)$-path in~$\Bout$.
We define a labeling~$\lambda$ of~$D$ as follows.
For each vertex~$v\neq r$, the unique arc of~$\Bin$ with tail~$v$ receives the label~$n-d^-(v)$ and the unique arc of~$\Bout$ with head~$v$ receives the label~$n-1+d^+(v)$.
Each arc that is contained in neither of the two branchings receives the label~$1$.
Since the two branchings are arc-disjoint, $\lambda$ is well-defined, and~$\lambda$ can clearly be computed in $\Oh(n+m)$~time.
Note that each arc of~$\Bin$ has a label in~$[n-1]$ and that each arc of~$\Bout$ has a label in~$[n,2n-2]$.

Let~$v$ be a vertex.
Along the $(v,r)$-path in~$\Bin$, the value~$d^-$ of the tails decreases by one with each arc.
Hence, the labels along this path are strictly increasing.
Similarly, along the $(r,v)$-path in~$\Bout$, the value~$d^+$ of the heads increases by one with each arc, which implies that the labels along this path are strictly increasing as well.
Consequently, for each ordered pair~$(u,v)$ of vertices, the concatenation of the $(u,r)$-path in~$\Bin$ and the $(r,v)$-path in~$\Bout$ is a temporal walk from~$u$ to~$v$.
Hence, $(D,\lambda)$ contains a temporal $(u,v)$-path, which implies that~$\lambda$ is temporally connecting.
\end{proof}

\subsection{Informed Times and Sealing Sequences}

For the remainder of this section, let~$(D,\lambda)$ with~$D=(V,A)$ be a temporally connected temporal digraph with~$n\geq 2$ vertices such that $\lambda\colon A\to[m]$ is a bijection.
For each~$i\in[1,m]$, we denote by~$a_i$ the arc with label~$i$.
Our goal is to show that~$D$ contains a good pair.
To this end, we consider two notions of time.

\begin{definition}\label{def:times}
The \emph{informed time}~$\informed(v)$ of a vertex~$v$ is the smallest~$i\in[0,m]$ such that for each vertex~$u\in V\setminus\{v\}$, there is a temporal $(u,v)$-path all of whose arcs have label at most~$i$.
For a nonempty vertex set~$Z$, we let $\informed(Z):=\min_{v\in Z}\informed(v)$.
The \emph{sealing time} of a nonempty vertex set~$Y\subsetneq V$ is $\sealed(Y):=\max\{\lambda(a): a\in\inarcs{Y}\}$.
\end{definition}

Informed times are well-defined since~$(D,\lambda)$ is temporally connected, and sealing times are well-defined since~$D$ is strongly connected, which implies that each nonempty proper subset of~$V$ is entered by at least one arc.
In terms of gossiping, $\informed(v)$ is the point in time at which~$v$ learns the last missing secret.
After the point in time~$\sealed(Y)$, no vertex of~$Y$ receives a call from outside of~$Y$.
Hence, each secret that the vertices of~$Y$ learn afterwards is already known to some vertex of~$Y$ at time~$\sealed(Y)$.

\begin{observation}\label{obs:completion}
For each vertex~$v$, the head of the arc~$a_{\informed(v)}$ is~$v$.
Consequently, $1\leq\informed(v)\leq\sealed(\{v\})$ for each vertex~$v$, and $\informed(u)\neq\informed(v)$ for each two distinct vertices~$u$ and~$v$.
\end{observation}
\begin{proof}
Let~$v$ be a vertex.
Since~$n\geq 2$ and each temporal path between distinct vertices contains at least one arc, $\informed(v)\geq 1$.
By the minimality of~$\informed(v)$, there is a vertex~$u\neq v$ such that some temporal $(u,v)$-path~$P$ has only arcs of label at most~$\informed(v)$, but no temporal $(u,v)$-path has only arcs of label at most~$\informed(v)-1$.
Hence, $P$ contains the arc~$a_{\informed(v)}$.
Since the labels along~$P$ are strictly increasing, $a_{\informed(v)}$ is the last arc of~$P$, which implies that its head is~$v$.
In particular, $a_{\informed(v)}$ enters~$\{v\}$, and thus~$\informed(v)\leq\sealed(\{v\})$.
\end{proof}

The key idea is to choose the root of the good pair with the help of the following sequence of vertex sets.

\begin{definition}\label{def:sequence}
For a nonempty vertex set~$Z$, the \emph{splitting time} of~$Z$ is
$\splittime(Z):=\min\{\sealed(Y):\emptyset\neq Y\subsetneq Z\}$, that is, the first
point in time at which some nonempty proper subset of~$Z$ is sealed, where we set~$\splittime(Z):=\infty$ if~$|Z|=1$.
A \emph{sealing sequence} of~$(D,\lambda)$ is a sequence~$(Z_0,\dots,Z_k)$ of vertex sets with~$Z_0=V$ such that
\begin{itemize}
\item for each~$j\in[1,k]$, we have $\splittime(Z_{j-1})<\informed(Z_{j-1})$ and~$Z_j$ is an inclusion-minimal set among all nonempty proper subsets~$Y$ of~$Z_{j-1}$ with~$\sealed(Y)=\splittime(Z_{j-1})$, and
\item $\splittime(Z_k)\geq\informed(Z_k)$.
\end{itemize}
For a sealing sequence~$(Z_0,\dots,Z_k)$, we let~$\sealed_0:=0$ and~$\sealed_j:=\sealed(Z_j)$ for each~$j\in[1,k]$.
\end{definition}

Intuitively, a sealing sequence is obtained by the following process.
Initially, the current set is~$V$.
Whenever a nonempty proper subset of the current set~$Z$ is sealed before the first vertex of~$Z$ has reached its informed time, we replace~$Z$ by a smallest subset that is sealed first.
Since the sets of the sequence are strictly decreasing, this process stops, and thus a sealing sequence exists.
The following lemma collects the properties of sealing sequences that we need.

\begin{lemma}\label{lem:sequence}
Let~$(Z_0,\dots,Z_k)$ be a sealing sequence of~$(D,\lambda)$.
Then, the following holds.
\begin{enumerate}
\item\label{it:enter} For each~$j\in[1,k]$, each arc that enters~$Z_j$ has label at most~$\sealed_j$.
\item\label{it:subsets} For each~$j\in[1,k]$ and each nonempty vertex set~$Y\subsetneq Z_{j-1}$, we have~$\sealed(Y)\geq\sealed_j$.
\item\label{it:last} For each nonempty vertex set~$Y\subsetneq Z_k$, we have~$\sealed(Y)\geq\informed(Z_k)$.
\item\label{it:increasing} $\sealed_0<\sealed_1<\dots<\sealed_k<\informed(Z_k)$.
\end{enumerate}
\end{lemma}
\begin{proof}
\Cref{it:enter} follows from the definition of sealing times.
\Cref{it:subsets,it:last} follow from the definition of~$\splittime$, since~$\sealed_j=\splittime(Z_{j-1})$ for each~$j\in[1,k]$ and since~$\splittime(Z_k)\geq\informed(Z_k)$.

It remains to show \Cref{it:increasing}.
Since all labels are positive, $\sealed_1>0=\sealed_0$ if~$k\geq 1$.
Let~$j\in[2,k]$.
Since~$Z_j$ is a nonempty proper subset of~$Z_{j-2}$, we have~$\sealed_j=\sealed(Z_j)\geq\splittime(Z_{j-2})=\sealed_{j-1}$.
Assume towards a contradiction that~$\sealed_j=\sealed_{j-1}$.
Then, $Z_j$ is a nonempty proper subset of~$Z_{j-2}$ with~$\sealed(Z_j)=\splittime(Z_{j-2})$ that is properly contained in~$Z_{j-1}$.
This contradicts the fact that~$Z_{j-1}$ is an inclusion-minimal set with these properties.
Hence, $\sealed_{j-1}<\sealed_j$.
Finally, if~$k\geq 1$, then $\sealed_k=\splittime(Z_{k-1})<\informed(Z_{k-1})\leq\informed(Z_k)$, since~$Z_k\subseteq Z_{k-1}$.
If~$k=0$, then $\sealed_0=0<\informed(Z_0)$ due to \Cref{obs:completion}.
\end{proof}

We remark that no set of a sealing sequence is a singleton:
If~$Z_j=\{v\}$ for some~$j\in[1,k]$, then \Cref{obs:completion} implies $\sealed_j=\sealed(\{v\})\geq\informed(v)\geq\informed(Z_{j-1})$, which contradicts~$\sealed_j=\splittime(Z_{j-1})<\informed(Z_{j-1})$.

\subsection{Constructing a Good Pair}

Fix a sealing sequence~$(Z_0,\dots,Z_k)$ of~$(D,\lambda)$ and let~$\ts:=\informed(Z_k)$.
Due to \Cref{obs:completion}, there is a unique vertex~$r\in Z_k$ with~$\informed(r)=\ts$.
We show that~$D$ contains a good pair rooted at~$r$.

\subparagraph*{The in-branching.}
By the definition of~$\ts$, for each vertex~$v\in V\setminus\{r\}$, there is at least one temporal $(v,r)$-path all of whose arcs have label at most~$\ts$.
Among all these paths, consider one whose first arc has the largest label.
We denote this first arc by~$f(v)$ and its label by~$\dep(v)$, the \emph{latest departure} of~$v$.
Let $\Ain:=\{f(v): v\in V\setminus\{r\}\}$ and let~$\Bin:=(V,\Ain)$.

\begin{lemma}\label{lem:inbranching}
The digraph~$\Bin$ is an in-branching of~$D$ rooted at~$r$.
Moreover, for each vertex~$v\in V\setminus\{r\}$, the $(v,r)$-path in~$\Bin$ is a temporal path all of whose arcs have label at most~$\ts$.
\end{lemma}
\begin{proof}
Let~$v\in V\setminus\{r\}$ and let~$w$ be the head of~$f(v)$.
We show that~$w=r$ or~$\dep(w)>\dep(v)$.
Assume that~$w\neq r$ and let~$P$ be a temporal $(v,r)$-path with first arc~$f(v)$ all of whose arcs have label at most~$\ts$.
Removing the first arc from~$P$ yields a temporal $(w,r)$-path all of whose arcs have label at most~$\ts$ and whose first arc has a label larger than~$\dep(v)$.
Hence, $\dep(w)>\dep(v)$.

By definition, each vertex of~$V\setminus\{r\}$ has out-degree exactly one in~$\Bin$ and~$r$ has out-degree zero in~$\Bin$.
Start at an arbitrary vertex~$v\in V\setminus\{r\}$ and repeatedly move from the current vertex~$x$ to the head of~$f(x)$, until~$r$ is reached.
By the above, the latest departures of the visited vertices are strictly increasing.
Hence, no vertex is visited twice, and the walk ends in~$r$.
The traversed arcs thus form a $(v,r)$-path in~$\Bin$ along which the labels are strictly increasing and at most~$\ts$.
\end{proof}

The next lemma shows that all arcs of~$\Bin$ that end outside of a set~$Z_j$ of the sealing sequence are used early.

\begin{lemma}\label{lem:early}
Let~$j\in[1,k]$.
Each arc of~$\Ain$ whose head is not contained in~$Z_j$ has a label smaller than~$\sealed_j$.
\end{lemma}
\begin{proof}
Let~$(u,w)\in\Ain$ with~$w\notin Z_j$.
Since~$r\in Z_k\subseteq Z_j$, we have~$w\neq r$.
By \Cref{lem:inbranching}, the $(u,r)$-path~$P$ in~$\Bin$ is temporal, and its first arc is~$(u,w)$.
Since~$w\notin Z_j$ and~$r\in Z_j$, some arc~$a$ of~$P$ after~$(u,w)$ enters~$Z_j$.
By \Cref{lem:sequence}~(\ref{it:enter}), $\lambda(a)\leq\sealed_j$.
Since~$P$ is temporal, we conclude $\lambda((u,w))<\lambda(a)\leq\sealed_j$.
\end{proof}

\subparagraph*{The out-branching.}
It remains to show that~$D-\Ain$ contains an out-branching rooted at~$r$.
The following lemma is the main technical step.
It shows that, even after removing the arcs of~$\Bin$, the vertex~$r$ reaches all vertices of~$Z_j$ inside of~$Z_j$, for each set~$Z_j$ of the sealing sequence.
Intuitively, we use two reasons why an arc is not contained in~$\Bin$:
its label is larger than~$\ts$, or its head lies outside of some set~$Z_j$ while its label is at least~$\sealed_j$ (\Cref{lem:early}).
The first reason applies to the last arc that enters a subset of~$Z_k\setminus\{r\}$, and the second reason applies to the last arc that enters a subset of~$Z_{j-1}\setminus Z_j$.

\begin{lemma}\label{lem:cut}
Let~$j\in[0,k]$ and let~$Y\subseteq Z_j\setminus\{r\}$ be a nonempty vertex set.
Then, there is an arc~$(u,w)\in A\setminus\Ain$ with~$u\in Z_j\setminus Y$ and~$w\in Y$.
\end{lemma}
\begin{proof}
We show the statement by induction over~$j$, starting with~$j=k$ and proceeding in decreasing order.

\emph{Base case~$j=k$.}
Since~$r\in Z_k\setminus Y$, the set~$Y$ is a nonempty proper subset of~$Z_k$.
Hence, \Cref{lem:sequence}~(\ref{it:last}) implies~$\sealed(Y)\geq\ts$.
By \Cref{obs:completion}, the arc with label~$\ts=\informed(r)$ has head~$r$.
Since~$r\notin Y$, this arc does not enter~$Y$, and thus~$\sealed(Y)>\ts$.
Let~$a=(u,w)$ be the arc with label~$\sealed(Y)$.
By the definition of sealing times, $a$ enters~$Y$, that is, $w\in Y$ and~$u\notin Y$.
Moreover, $a\notin\Ain$, since each arc of~$\Ain$ has label at most~$\ts$ due to \Cref{lem:inbranching}.
It remains to show that~$u\in Z_k$.
If~$k=0$, this is trivially the case.
Otherwise, assume towards a contradiction that~$u\notin Z_k$.
Then, $a$ enters~$Z_k$, since~$w\in Y\subseteq Z_k$.
Hence, \Cref{lem:sequence}~(\ref{it:enter}) and~(\ref{it:increasing}) imply $\lambda(a)\leq\sealed_k<\ts$, a contradiction to~$\lambda(a)=\sealed(Y)>\ts$.

\emph{Inductive step.}
Let~$j\in[1,k]$ and assume that the statement holds for~$j$.
We show that it holds for~$j-1$.
Let~$Y\subseteq Z_{j-1}\setminus\{r\}$ be a nonempty vertex set.
We distinguish two cases.

\textbf{Case 1: $Y\cap Z_j\neq\emptyset$.}
By the induction hypothesis for the set~$Y\cap Z_j\subseteq Z_j\setminus\{r\}$, there is an arc~$(u,w)\in A\setminus\Ain$ with~$u\in Z_j\setminus(Y\cap Z_j)$ and~$w\in Y\cap Z_j$.
Since~$Z_j\subseteq Z_{j-1}$, we have~$u\in Z_{j-1}\setminus Y$ and~$w\in Y$.

\textbf{Case 2: $Y\cap Z_j=\emptyset$.}
Since~$r\in Z_{j-1}\setminus Y$, the set~$Y$ is a nonempty proper subset of~$Z_{j-1}$, and thus~$\sealed(Y)\geq\sealed_j$ due to \Cref{lem:sequence}~(\ref{it:subsets}).
Let~$a=(u,w)$ be the arc with label~$\sealed(Y)$.
Then, $a$ enters~$Y$, that is, $w\in Y$ and~$u\notin Y$.
Since~$w\notin Z_j$ and~$\lambda(a)\geq\sealed_j$, \Cref{lem:early} implies~$a\notin\Ain$.
It remains to show that~$u\in Z_{j-1}$.
If~$j=1$, this is trivially the case.
Otherwise, assume towards a contradiction that~$u\notin Z_{j-1}$.
Then, $a$ enters~$Z_{j-1}$, since~$w\in Y\subseteq Z_{j-1}$.
Hence, \Cref{lem:sequence}~(\ref{it:enter}) and~(\ref{it:increasing}) imply $\lambda(a)\leq\sealed_{j-1}<\sealed_j$, a contradiction to~$\lambda(a)=\sealed(Y)\geq\sealed_j$.
\end{proof}

We are now ready to prove our main result.

\begin{proof}[Proof of \Cref{thm:main}]
If~$D$ contains a good pair, then~$D$ is label-connected by \Cref{lem:easy}.

For the converse, let~$D=(V,A)$ be a label-connected digraph.
If~$D$ has only one vertex~$r$, then the pair consisting of two copies of the digraph~$(\{r\},\emptyset)$ is a good pair of~$D$ rooted at~$r$.
Otherwise, by \Cref{obs:bijective}, there is a temporally connecting labeling~$\lambda\colon A\to[m]$ of~$D$ that is a bijection.
Let~$(Z_0,\dots,Z_k)$ be a sealing sequence of~$(D,\lambda)$ and let~$r$, $\Ain$, and~$\Bin$ be defined as above.
By \Cref{lem:inbranching}, $\Bin$ is an in-branching of~$D$ rooted at~$r$.
Since~$Z_0=V$, \Cref{lem:cut} for~$j=0$ implies that each nonempty vertex set~$Y\subseteq V\setminus\{r\}$ is entered by at least one arc of~$D-\Ain$.
Hence, $D-\Ain$ contains an out-branching~$\Bout$ rooted at~$r$.
By construction, $\Bin$ and~$\Bout$ are arc-disjoint, and thus~$(\Bin,\Bout)$ is a good pair of~$D$ rooted at~$r$.
\end{proof}

\subsection{Computing a Good Pair}

The proof of \Cref{thm:main} is constructive and leads to a polynomial-time algorithm.

\begin{proposition}\label{prop:algo}
Given a digraph~$D$ and a temporally connecting labeling of~$D$, one can compute a good pair of~$D$ in polynomial time.
\end{proposition}
\begin{proof}
We assume that~$D$ has at least two vertices, as the statement is trivial otherwise.
By the proof of \Cref{obs:bijective}, we can compute a temporally connecting labeling~$\lambda\colon A\to[m]$ of~$D$ that is a bijection in polynomial time.
The informed times of all vertices can be computed in~$\Oh(n\cdot m)$ time by considering the arcs in the order of their labels and maintaining, for each vertex~$v$, the set of vertices~$u$ for which a temporal $(u,v)$-path exists so far.

Next, we describe how to compute a sealing sequence.
Let~$Z$ be a vertex set with~$|Z|\geq 2$.
For~$i\in[0,m]$, let~$D_{>i}$ denote the digraph obtained from~$D$ by removing all arcs of label at most~$i$, and for a vertex~$y$, let~$P_i(y)$ denote the set of vertices~$u$ such that~$D_{>i}$ contains a $(u,y)$-path.
Note that~$y\in P_i(y)$.
For each nonempty vertex set~$Y\subsetneq V$, we have~$\sealed(Y)\leq i$ if and only if no arc of~$D_{>i}$ enters~$Y$.
Moreover, $P_i(y)$ is the inclusion-minimal vertex set that contains~$y$ and that is not entered by any arc of~$D_{>i}$.
Hence, $\splittime(Z)$ is the smallest~$i\in[0,m]$ for which~$P_i(y)\subsetneq Z$ for at least one~$y\in Z$.
Since~$P_i(y)\supseteq P_{i+1}(y)$ for each~$i\in[0,m-1]$, this value can be found by a binary search with~$\Oh(n\cdot\log m)$ graph searches in total.
Moreover, for~$i=\splittime(Z)$, let~$Y^*$ be a smallest set among all sets~$P_i(y)$ with~$y\in Z$ and~$P_i(y)\subsetneq Z$.
Then, $\sealed(Y^*)=\splittime(Z)$, and~$Y^*$ is an inclusion-minimal set among all nonempty proper subsets of~$Z$ with sealing time~$\splittime(Z)$:
Each such subset~$Y$ contains the set~$P_i(y)$ for each~$y\in Y$, and thus~$Y$ is not properly contained in~$Y^*$ by the choice of~$Y^*$.
Consequently, starting with~$Z_0=V$, we can compute a sealing sequence set by set.
Since the sets of the sequence are strictly decreasing, the sequence consists of at most~$n$ sets and can be computed in~$\Oh(n^2\cdot m\cdot\log m)$ time.

Given the sealing sequence, we obtain the root~$r$ and the value~$\ts$.
To compute the latest departures, we consider the arcs~$a_{\ts},a_{\ts-1},\dots,a_1$ in this order.
When considering an arc~$a_i=(u,w)$ with~$u\neq r$ for which~$f(u)$ is not yet defined, we set~$f(u):=a_i$ if~$w=r$ or~$f(w)$ is already defined.
This is correct for the following reasons.
On the one hand, by the proof of \Cref{lem:inbranching}, the head~$w$ of~$f(u)$ fulfills~$w=r$ or~$\dep(w)>\dep(u)$.
On the other hand, if~$a_i=(u,w)$ is an arc with~$i\leq\ts$ such that~$w=r$ or~$\dep(w)>i$, then~$a_i$ followed by a temporal $(w,r)$-path with first arc~$f(w)$ is a temporal walk from~$u$ to~$r$.
This walk contains a temporal $(u,r)$-path whose first arc has label at least~$i$, and thus~$\dep(u)\geq i$.
Hence, $\dep(u)$ is the largest~$i\in[1,\ts]$ such that~$a_i=(u,w)$ for some vertex~$w$ with~$w=r$ or~$\dep(w)>i$, and, since the arcs are considered by decreasing labels, $\dep(w)>i$ holds if and only if~$f(w)$ is already defined when~$a_i$ is considered.
Finally, an out-branching of~$D-\Ain$ rooted at~$r$, which exists by the proof of \Cref{thm:main}, can be computed by a graph search.
\end{proof}

We made no attempt to optimize the running time of the algorithm behind \Cref{prop:algo}.

\section{Consequences}\label{sec:consequences}

In this section, we discuss consequences of \Cref{thm:main}.

\subsection{The Number of Arcs}

A label-connected digraph~$D$ is \emph{arc-minimal} if for each arc~$a$ of~$D$, the digraph obtained from~$D$ by removing~$a$ is not label-connected.

\begin{corollary}\label{cor:arcs}
Each label-connected digraph with~$n$ vertices contains a label-connected spanning subdigraph with exactly~$2n-2$ arcs.
In particular, each label-connected digraph has at least~$2n-2$ arcs, and each arc-minimal label-connected digraph has exactly~$2n-2$ arcs.
Moreover, a digraph with exactly~$2n-2$ arcs is label-connected if and only if its arc set can be partitioned into the arc sets of an in-branching and an out-branching that are rooted at the same vertex.
\end{corollary}
\begin{proof}
Let~$D$ be a label-connected digraph and let~$(\Bin,\Bout)$ be a good pair of~$D$, which exists by \Cref{thm:main}.
The union of~$\Bin$ and~$\Bout$ is a spanning subdigraph of~$D$ with exactly~$2n-2$ arcs, and it is label-connected due to \Cref{lem:easy}.
This implies the first two statements.
The third statement follows from \Cref{thm:main}, since a good pair of a digraph with exactly~$2n-2$ arcs contains all arcs of the digraph.
\end{proof}

The lower bound of~$2n-2$ arcs is the mentioned result of Harary and Schwenk~\cite{HS74}.
In the undirected setting, the minimum number of edges of a label-connected graph with~$n\geq 4$ vertices is~$2n-4$~\cite{GCV91}.
We emphasize that \Cref{cor:arcs} is a statement about digraphs and not about temporal digraphs, that is, relabeling the arcs is essential.
For example, consider the temporal digraph with vertex set~$\{x,y,z\}$ that consists of the arcs~$(x,y)$, $(y,x)$, $(z,x)$, $(z,y)$, and~$(y,z)$ with the labels~$1$, $2$, $3$, $4$, and~$5$, respectively.
This temporal digraph is temporally connected, but removing any of its five arcs destroys this property.

\subsection{NP-Hardness for the Sparsest Instances}

Next, we prove \Cref{thm:hardness}.
A digraph is \emph{$2$-regular} if each vertex has in-degree two and out-degree two.
We reduce from the problem of deciding whether a $2$-regular digraph contains two arc-disjoint Hamiltonian cycles, which is NP-complete~\cite{Per84,BJY12}.
Note that two arc-disjoint Hamiltonian cycles of a $2$-regular digraph together contain all arcs of the digraph.
First, we show that this problem remains NP-hard on oriented graphs.

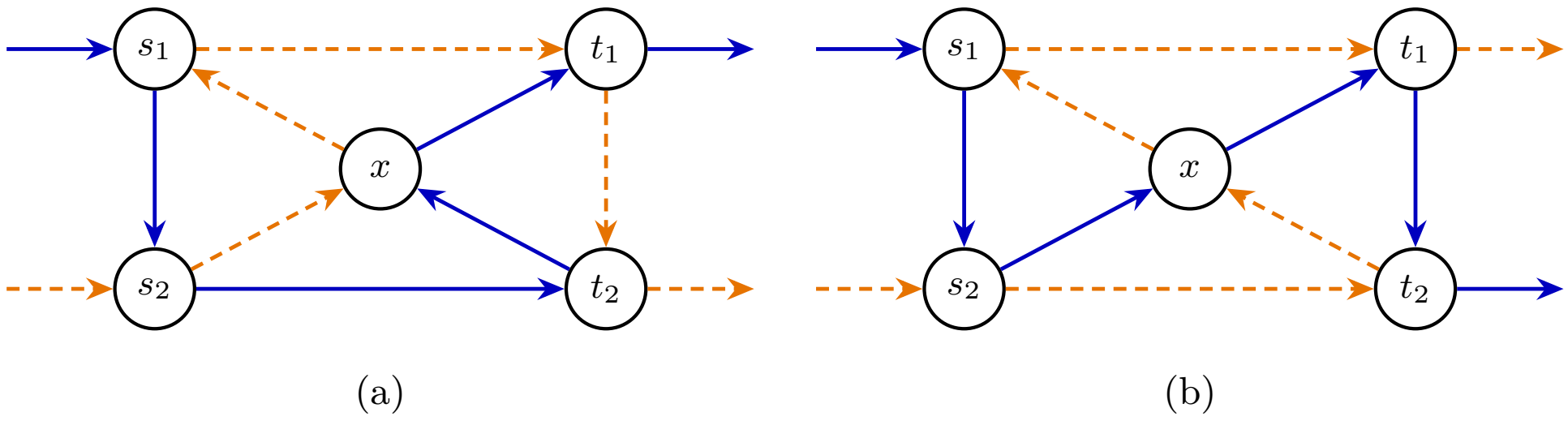
\begin{figure}[t]
\centering
\begin{tikzpicture}[
  vertex/.style={circle,draw,thick,inner sep=0pt,minimum size=6.5mm,fill=white,font=\footnotesize},
  arc/.style={-{Stealth[length=2.2mm,width=1.8mm]},line width=0.9pt},
  pa/.style={arc,blue!75!black},
  pb/.style={arc,orange!90!black,densely dashed},
  x=1.15cm,y=1.15cm]
  \foreach \panel/\shift in {a/0,b/6.6}{
    \begin{scope}[xshift=\shift cm]
      \node[vertex] (s1\panel) at (0,1.7) {$s_1$};
      \node[vertex] (s2\panel) at (0,0) {$s_2$};
      \node[vertex] (x\panel)  at (1.6,0.85) {$x$};
      \node[vertex] (t1\panel) at (3.2,1.7) {$t_1$};
      \node[vertex] (t2\panel) at (3.2,0) {$t_2$};
      \coordinate (i1\panel) at (-1.05,1.7);
      \coordinate (i2\panel) at (-1.05,0);
      \coordinate (o1\panel) at (4.25,1.7);
      \coordinate (o2\panel) at (4.25,0);
      \node[font=\small] at (1.6,-0.75) {(\panel)};
    \end{scope}
  }
  
  \draw[pa] (i1a) -- (s1a); \draw[pa] (s1a) -- (s2a); \draw[pa] (s2a) -- (t2a); \draw[pa] (t2a) -- (xa); \draw[pa] (xa) -- (t1a); \draw[pa] (t1a) -- (o1a);
  \draw[pb] (i2a) -- (s2a); \draw[pb] (s2a) -- (xa); \draw[pb] (xa) -- (s1a); \draw[pb] (s1a) -- (t1a); \draw[pb] (t1a) -- (t2a); \draw[pb] (t2a) -- (o2a);
  
  \draw[pa] (i1b) -- (s1b); \draw[pa] (s1b) -- (s2b); \draw[pa] (s2b) -- (xb); \draw[pa] (xb) -- (t1b); \draw[pa] (t1b) -- (t2b); \draw[pa] (t2b) -- (o2b);
  \draw[pb] (i2b) -- (s2b); \draw[pb] (s2b) -- (t2b); \draw[pb] (t2b) -- (xb); \draw[pb] (xb) -- (s1b); \draw[pb] (s1b) -- (t1b); \draw[pb] (t1b) -- (o1b);
\end{tikzpicture}
\caption{The digraph~$X$ used in the proof of \Cref{lem:oriented}, together with the two external arcs entering~$X$ and the two external arcs leaving~$X$.
(a)~A partition of the arc set of~$X$ into a Hamiltonian $(s_1,t_1)$-path (solid blue) and a Hamiltonian $(s_2,t_2)$-path (dashed orange).
(b)~A partition into a Hamiltonian $(s_1,t_2)$-path (solid blue) and a Hamiltonian $(s_2,t_1)$-path (dashed orange).}
\label{fig:gadget}
\end{figure}

\begin{lemma}\label{lem:oriented}
Given a $2$-regular digraph~$H$, one can compute in linear time a $2$-regular oriented graph~$H'$ such that~$H$ contains two arc-disjoint Hamiltonian cycles if and only if~$H'$ contains two arc-disjoint Hamiltonian cycles.
\end{lemma}
\begin{proof}
Let~$X$ be the digraph with vertex set~$\{s_1,s_2,t_1,t_2,x\}$ that consists of the eight arcs $(s_1,s_2)$, $(s_2,t_2)$, $(t_2,x)$, $(x,t_1)$, $(s_2,x)$, $(x,s_1)$, $(s_1,t_1)$, and~$(t_1,t_2)$; see \Cref{fig:gadget}.
Note that~$X$ is an oriented graph.
Moreover, the arc set of~$X$ can be partitioned into the arc sets of a Hamiltonian $(s_1,t_1)$-path and a Hamiltonian $(s_2,t_2)$-path, namely the paths that visit the vertices in the orders $(s_1,s_2,t_2,x,t_1)$ and $(s_2,x,s_1,t_1,t_2)$.
It can also be partitioned into the arc sets of a Hamiltonian $(s_1,t_2)$-path and a Hamiltonian $(s_2,t_1)$-path, namely the paths that visit the vertices in the orders $(s_1,s_2,x,t_1,t_2)$ and $(s_2,t_2,x,s_1,t_1)$.

We obtain~$H'$ from~$H$ by replacing each vertex~$v$ of~$H$ by a copy~$X_v$ of~$X$ as follows:
One of the two arcs of~$H$ with head~$v$ receives the copy of~$s_1$ as its new head and the other one receives the copy of~$s_2$ as its new head.
Similarly, one of the two arcs of~$H$ with tail~$v$ receives the copy of~$t_1$ as its new tail and the other one receives the copy of~$t_2$ as its new tail.
We call the arcs of~$H'$ that correspond to arcs of~$H$ \emph{external}.
Clearly, $H'$ is $2$-regular and can be computed in linear time.
The tail of each external arc is a copy of~$t_1$ or~$t_2$, its head is a copy of~$s_1$ or~$s_2$ in a different copy of~$X$, and no two external arcs have the same tail.
Hence, no two external arcs are parallel, no two external arcs form a cycle of length two, and no external arc is parallel or opposite to an arc inside of a copy of~$X$.
Since~$X$ is an oriented graph, this implies that~$H'$ is an oriented graph.

$(\Rightarrow)$
Let~$C_1$ and~$C_2$ be two arc-disjoint Hamiltonian cycles of~$H$ and let~$v$ be a vertex of~$H$.
Each of the two cycles contains exactly one of the two arcs with head~$v$ and exactly one of the two arcs with tail~$v$.
Hence, there are~$i,j\in\{1,2\}$ such that in~$H'$, the external arc of~$C_1$ that enters~$X_v$ ends in the copy of~$s_i$ and the external arc of~$C_1$ that leaves~$X_v$ starts in the copy of~$t_j$, while the corresponding external arcs of~$C_2$ end in the copy of~$s_{3-i}$ and start in the copy of~$t_{3-j}$.
By the above, the arc set of~$X_v$ can be partitioned into the arc sets of a Hamiltonian path from the copy of~$s_i$ to the copy of~$t_j$ and a Hamiltonian path from the copy of~$s_{3-i}$ to the copy of~$t_{3-j}$.
Replacing, for each vertex~$v$ of~$H$, the vertex~$v$ in~$C_1$ by the first of these paths and in~$C_2$ by the second of these paths yields two arc-disjoint Hamiltonian cycles of~$H'$.

$(\Leftarrow)$
Let~$C'_1$ and~$C'_2$ be two arc-disjoint Hamiltonian cycles of~$H'$ and let~$v$ be a vertex of~$H$.
Exactly two arcs of~$H'$ enter the vertex set of~$X_v$.
Since~$H$ has more than one vertex, each of the two cycles contains at least one and thus exactly one of these two arcs.
Consequently, each of the two cycles visits the five vertices of~$X_v$ consecutively.
Hence, contracting each copy of~$X$ to a single vertex turns~$C'_1$ and~$C'_2$ into two arc-disjoint Hamiltonian cycles of~$H$.
\end{proof}

\begin{proof}[Proof of \Cref{thm:hardness}]
\DG{} is contained in NP, since a temporally connecting labeling can be verified in polynomial time.

To show NP-hardness, let~$H$ be a $2$-regular oriented graph with~$N\geq 2$ vertices.
By \Cref{lem:oriented}, it is NP-hard to decide whether~$H$ contains two arc-disjoint Hamiltonian cycles.
We may assume that~$H$ is strongly connected, since otherwise~$H$ contains no Hamiltonian cycle.
Let~$a$ be an arbitrary vertex of~$H$.
We obtain a digraph~$D$ from~$H$ by replacing~$a$ by three new vertices~$a^-$, $r$, and~$a^+$ as follows:
Each arc of~$H$ with head~$a$ becomes an arc with head~$a^-$, each arc of~$H$ with tail~$a$ becomes an arc with tail~$a^+$, and we add the two arcs~$(a^-,r)$ and~$(r,a^+)$.
The digraph~$D$ has~$n=N+2$ vertices and~$2N+2=2n-2$ arcs.
Since~$H$ is an oriented graph, $D$ is an oriented graph as well.
Moreover, each vertex of~$D$ has in-degree at most two and out-degree at most two; more precisely, $a^+$ has in-degree one and out-degree two, $a^-$ has in-degree two and out-degree one, $r$ has in-degree one and out-degree one, and each other vertex has in-degree two and out-degree two.
Note that~$H$ is obtained from~$D-r$ by identifying~$a^-$ and~$a^+$.
Hence, each Hamiltonian cycle of~$H$ that is started at~$a$ corresponds to a Hamiltonian $(a^+,a^-)$-path of~$D-r$ and vice versa.
Consequently, $H$ contains two arc-disjoint Hamiltonian cycles if and only if~$D-r$ contains two arc-disjoint Hamiltonian $(a^+,a^-)$-paths.
Moreover, $D$ is strongly connected, since~$H$ is strongly connected.
By \Cref{thm:main}, it thus suffices to show that~$D$ contains a good pair if and only if~$D-r$ contains two arc-disjoint Hamiltonian $(a^+,a^-)$-paths.

$(\Leftarrow)$
Let~$P_1$ and~$P_2$ be two arc-disjoint Hamiltonian $(a^+,a^-)$-paths of~$D-r$.
Then, the arc~$(r,a^+)$ followed by~$P_1$ is a Hamiltonian path of~$D$ that starts in~$r$, and thus the arcs of this path form an out-branching of~$D$ rooted at~$r$.
Similarly, $P_2$ followed by the arc~$(a^-,r)$ is a Hamiltonian path of~$D$ that ends in~$r$, and thus its arcs form an in-branching of~$D$ rooted at~$r$.
Since~$P_1$ and~$P_2$ are arc-disjoint, these two branchings form a good pair of~$D$.

$(\Rightarrow)$
Let~$(\Bin,\Bout)$ be a good pair of~$D$ rooted at some vertex~$x$.
Since~$D$ has exactly~$2n-2$ arcs, each arc of~$D$ is contained in exactly one of~$\Bin$ and~$\Bout$.
First, we show that~$x=r$.
Assume towards a contradiction that~$x\neq r$.
Then, $r$ has in-degree one in~$\Bout$ and out-degree one in~$\Bin$, which implies that~$(a^-,r)$ is an arc of~$\Bout$ and that~$(r,a^+)$ is an arc of~$\Bin$.
Since~$(r,a^+)$ is the only arc of~$D$ with head~$a^+$, the vertex~$a^+$ has in-degree zero in~$\Bout$, and thus~$x=a^+$.
Since~$(a^-,r)$ is the only arc of~$D$ with tail~$a^-$, the vertex~$a^-$ has out-degree zero in~$\Bin$, and thus~$x=a^-$, a contradiction.

Hence, $x=r$.
Since~$r$ has out-degree zero in~$\Bin$ and in-degree zero in~$\Bout$, the arc~$(r,a^+)$ is contained in~$\Bout$ and the arc~$(a^-,r)$ is contained in~$\Bin$.
Recall that each vertex~$v\neq r$ has exactly one incoming arc in~$\Bout$ and exactly one outgoing arc in~$\Bin$, and that all other arcs with head~$v$ are contained in~$\Bin$ and all other arcs with tail~$v$ are contained in~$\Bout$.
By the in- and out-degrees in~$D$, this implies that in~$\Bout$, the vertex~$a^-$ has out-degree zero and each other vertex has out-degree exactly one.
Since each out-branching in which each vertex has out-degree at most one is a Hamiltonian path that starts in the root, $\Bout$ is a Hamiltonian $(r,a^-)$-path of~$D$ with first arc~$(r,a^+)$.
Symmetrically, in~$\Bin$, the vertex~$a^+$ has in-degree zero and each other vertex has in-degree exactly one, and thus~$\Bin$ is a Hamiltonian $(a^+,r)$-path of~$D$ with last arc~$(a^-,r)$.
Removing~$r$ from both paths yields two arc-disjoint Hamiltonian $(a^+,a^-)$-paths of~$D-r$.
\end{proof}

As discussed in \Cref{sec:intro}, \Cref{thm:hardness} shows that the tractability results for the undirected problem with respect to the excess and the maximum degree~\cite{GCV91,KMMMS26} do not transfer to the directed problem.
We remark that Bang-Jensen and Simonsen~\cite{BS13} showed that it is NP-complete to decide whether the arc set of a digraph with~$2n-2$ arcs can be partitioned into the arc sets of an out-branching and an in-branching, where the roots of the two branchings may differ.
Our reduction is in the same spirit and additionally enforces a common root.

\subsection{Temporalizations with One Label per Arc}

A \emph{temporalization} of a digraph assigns time labels to its arcs.
If each arc may receive several labels, then each strongly connected digraph admits a temporalization with at most two labels per arc in which all ordered pairs of vertices are connected by temporal paths~\cite{MMS19}: it suffices to label an arbitrary in-branching and an arbitrary out-branching with the same root as in the proof of \Cref{lem:easy}.
\Cref{thm:main} states that one label per arc suffices exactly if these two branchings can be chosen to be arc-disjoint.
Since parallel arcs are allowed, \Cref{thm:main} moreover covers the setting where each arc~$a$ may receive up to~$c(a)$ labels for some given capacities~$c$: it suffices to replace each arc~$a$ by~$c(a)$ parallel arcs.

Balliu et al.~\cite{BBCOV23} asked for a temporalization with one label per arc that maximizes the number of ordered pairs of vertices that are connected by temporal paths.
By \Cref{thm:main}, all pairs can be connected if and only if the digraph contains a good pair, and by \Cref{thm:hardness}, it is NP-hard to decide whether this is the case, even on strongly connected oriented graphs with exactly~$2n-2$ arcs.
In contrast, a constant fraction of all ordered pairs can be connected in each strongly connected digraph:
As conjectured by Balliu et al.~\cite{BBCOV23}, Bessy et al.~\cite{BTV24} showed that each strongly connected digraph contains an in-branching and an out-branching of two subdigraphs that are arc-disjoint, have the same root, and each have size at least~$n/6$.
Labeling the arcs of these two branchings as in the proof of \Cref{lem:easy} yields a temporal path from each vertex of the former to each vertex of the latter.
By \Cref{thm:main}, this strategy is without alternative if all ordered pairs have to be connected.

\subsection{Label-Connected Orientations}\label{sec:orientations}

In \DG{}, the direction of each call is prescribed.
In the gossip literature, one-way calls were also studied in undirected networks, where each connection can be used in either direction; this is known as the \emph{telegraph} or \emph{half-duplex} communication mode~\cite{KCV92,HKPRU05}.
If each connection may again be used for at most one call, then it remains to choose the direction in which each connection is used, and we arrive at the following question:
Given an undirected multigraph~$G$, can the edges of~$G$ be oriented such that the resulting digraph is label-connected?

Formally, an \emph{undirected multigraph}~$G=(V,E)$ consists of a finite set~$V$ of vertices and a finite set~$E$ of edges, where each edge has two distinct endpoints, and an \emph{orientation} of~$G$ is a digraph with vertex set~$V$ that is obtained by replacing each edge of~$G$ with endpoints~$u$ and~$v$ by either a $(u,v)$-arc or a $(v,u)$-arc.
Note that parallel edges may be oriented differently and that the orientations of undirected graphs without parallel edges are exactly the oriented graphs.
\Cref{thm:main} yields a complete answer to the above question.

\begin{corollary}\label{cor:orientation}
An undirected multigraph~$G$ has a label-connected orientation if and only if~$G$ contains two edge-disjoint spanning trees.
Moreover, in this case, for each vertex~$r$ of~$G$, there is an orientation of~$G$ that contains a good pair rooted at~$r$.
\end{corollary}
\begin{proof}
Let~$T_1$ and~$T_2$ be two edge-disjoint spanning trees of~$G$ and let~$r$ be a vertex of~$G$.
We orient each edge of~$T_1$ towards~$r$, that is, from its endpoint with the larger distance to~$r$ in~$T_1$ to its other endpoint, we orient each edge of~$T_2$ away from~$r$, and we orient each remaining edge arbitrarily.
In the resulting orientation~$D$ of~$G$, the arcs that correspond to the edges of~$T_1$ form an in-branching rooted at~$r$ and the arcs that correspond to the edges of~$T_2$ form an out-branching rooted at~$r$.
Since~$T_1$ and~$T_2$ are edge-disjoint, these two branchings form a good pair of~$D$ rooted at~$r$, and thus~$D$ is label-connected due to \Cref{lem:easy}.

Conversely, let~$D$ be a label-connected orientation of~$G$.
By \Cref{thm:main}, $D$ contains a good pair~$(\Bin,\Bout)$.
The edges of~$G$ that correspond to the arcs of~$\Bin$ form a spanning tree of~$G$, and so do the edges of~$G$ that correspond to the arcs of~$\Bout$.
Since each edge of~$G$ corresponds to exactly one arc of~$D$ and since~$\Bin$ and~$\Bout$ are arc-disjoint, these two spanning trees are edge-disjoint.
\end{proof}

By the classical theorem of Nash-Williams~\cite{NW61} and Tutte~\cite{Tut61}, a multigraph contains two edge-disjoint spanning trees if and only if for each partition of its vertex set into~$p$ parts, at least~$2(p-1)$ edges have their endpoints in distinct parts.
Moreover, two edge-disjoint spanning trees can be computed in polynomial time if they exist, for example, by matroid union (see~\cite{Sch03}).
Together with \Cref{lem:easy}, we obtain the following.

\begin{corollary}\label{cor:orientation-algo}
One can decide in polynomial time whether a given undirected multigraph has a label-connected orientation and, if this is the case, compute such an orientation together with a temporally connecting labeling.
\end{corollary}

Hence, if each connection may be used for at most one call, then deciding whether complete gossiping is possible is NP-complete for two-way calls~\cite{GCV91} and for one-way calls with prescribed directions (\Cref{thm:hardness}), but it is polynomial-time solvable for one-way calls whose directions can be chosen.
The problem is NP-hard again if the directions of only some of the calls are prescribed, since this generalizes \DG{}.
In contrast, if each connection may be used for one call in each direction, that is, if each edge of~$G$ is replaced by two opposite arcs, then the resulting digraph is label-connected if and only if~$G$ is connected: orienting a spanning tree of~$G$ both towards and away from an arbitrary root yields a good pair.

\Cref{cor:orientation} can be seen as a temporal analogue of the theorem of Robbins~\cite{Rob39}, which states that an undirected graph has a strongly connected orientation if and only if it is $2$-edge-connected.
Since each $4$-edge-connected multigraph contains two edge-disjoint spanning trees~\cite{NW61,Tut61}, each $4$-edge-connected multigraph has a label-connected orientation.
\Cref{cor:orientation} also complements a result of Göbel et al.~\cite{GCV91} for two-way calls.
For an undirected graph~$G$, let~$\theta(G)$ denote the minimum number of edges that have to be added to~$G$ to obtain a multigraph with two edge-disjoint spanning trees.
Göbel et al.~\cite{GCV91} showed that~$\theta(G)\leq 1$ is sufficient and that~$\theta(G)\leq 2$ is necessary for~$G$ to be label-connected.
By \Cref{cor:orientation}, $\theta(G)=0$ is necessary and sufficient for~$G$ to have a label-connected orientation.

We remark that the forward direction of \Cref{cor:orientation} can also be derived from the lower bound of Harary and Schwenk~\cite{HS74} without using \Cref{thm:main}:
Consider a temporally connected temporal digraph~$(D,\lambda)$ and a partition of its vertex set into~$p$ parts.
Contracting each part into a single vertex and removing the arcs inside of the parts yields a temporal digraph with~$p$ vertices that is temporally connected, since each temporal path of~$(D,\lambda)$ between vertices of two distinct parts is turned into a temporal walk between the corresponding two vertices.
Hence, at least~$2p-2$ arcs of~$D$ have their endpoints in distinct parts~\cite{HS74}, and thus the undirected multigraph that underlies~$D$ contains two edge-disjoint spanning trees~\cite{NW61,Tut61}.
From this point of view, \Cref{thm:main} states that these two spanning trees can always be chosen such that they form an in-branching and an out-branching of~$D$ with a common root.
By \Cref{thm:hardness}, it is NP-hard to decide whether this is possible in a given digraph, whereas the existence of the two spanning trees can be checked in polynomial time.

\section{Conclusion}\label{sec:conclusion}

We showed that a digraph is label-connected if and only if it contains an in-branching and an out-branching that are arc-disjoint and rooted at the same vertex, which answers a question of Burosch and Laborde~\cite{BL92}.
Hence, for one-way calls, complete gossiping along the arcs of a network is possible if and only if it is possible via a pivot that first gathers and then broadcasts all secrets.
Our proof identifies such a pivot with the help of sealing sequences.
We believe that this tool is of independent interest for the analysis of temporal digraphs.

There are several directions for future work.
For example, \Cref{thm:hardness} rules out efficient algorithms for \DG{} on very sparse digraphs of small degree, where the undirected problem is tractable.
It would be interesting to identify structural parameters for which \DG{} is fixed-parameter tractable.
A natural candidate is the treewidth of the underlying undirected graph, for which the undirected problem can be solved in single-exponential time~\cite{KMMMS26}.
We also leave open whether \DG{} remains NP-hard on planar digraphs.

One may also ask for labelings that connect only some pairs of vertices.
Is there an analogue of \Cref{thm:main} for digraphs that admit a labeling in which all ordered pairs of a given set of terminals are connected by temporal paths?
More generally, the ordered pairs that have to be connected can be prescribed by a request digraph~$R$.
Bellitto et al.~\cite{BBCEM26} determined the minimum number of labels that are needed to connect all requested pairs if the temporal digraph can be designed freely, and Erlebach et al.~\cite{EMM25} studied the problem of deciding whether some temporal graph or temporal digraph connects exactly the requested pairs.
In both settings, the network is not prescribed.
In the spirit of \DG{}, we ask for which digraphs~$D$ and request digraphs~$R$ on the same vertex set there is a labeling of~$D$ such that for each arc~$(u,v)$ of~$R$, there is a temporal $(u,v)$-path.
\Cref{thm:main} answers this question for complete request digraphs.

\subparagraph{AI Disclosure.}
We used Claude for mathematical
brainstorming, literature discovery, proof writing, consistency checks, and language
editing. 
We checked and revised all mathematical arguments, bibliographic claims, and formulations, and take full responsibility for the manuscript.

\bibliography{bib}

\end{document}